\documentclass[reprint,superscriptaddress,amsmath,amssymb,aps,prl]{revtex4-2}

\usepackage{graphicx}
\usepackage{dcolumn}
\usepackage{bm}

\usepackage{xcolor}

\def\ga{\,\,\raise0.14em\hbox{$>$}\kern-0.76em\lower0.28em\hbox
{$\sim$}\,\,}
\def\la{\,\,\raise0.14em\hbox{$<$}\kern-0.76em\lower0.28em\hbox
{$\sim$}\,\,}

\usepackage[normalem]{ulem}
\begin{document}


\title{ Investigation of the low-energy enhancement in the $\gamma$-ray strength function of  $^{100}$Zr} 

\author{A. Sebastian}
\affiliation{Facility for Rare Isotope Beams, Michigan State University, East Lansing, Michigan 48824,
USA}
\affiliation{Department of Physics and Astronomy, Michigan State University, East Lansing, Michigan 48824, USA}

\author{M. K. Smith}
\affiliation{Facility for Rare Isotope Beams, Michigan State University, East Lansing, Michigan 48824,
USA}

\author{A. Spyrou}
\affiliation{Facility for Rare Isotope Beams, Michigan State University, East Lansing, Michigan 48824,
USA}
\affiliation{Department of Physics and Astronomy, Michigan State University, East Lansing, Michigan 48824, USA}

\author{S. Goriely}
\affiliation{Institute of Astronomy and Astrophysics, Universit\'e libre de Bruxelles (ULB), 1050 Brussels, Belgium}

\author{S. Hilaire}
\affiliation{CEA, DAM, DIF, F-91297 Arpajon, France}
\affiliation{Universit\'e Paris-Saclay, CEA, LMCE, 91680 Bruy\`eres-le-Ch\^atel, France}

\author{S. Péru}
\affiliation{CEA, DAM, DIF, F-91297 Arpajon, France}
\affiliation{Universit\'e Paris-Saclay, CEA, LMCE, 91680 Bruy\`eres-le-Ch\^atel, France}

\author{H. C. Berg}
\affiliation{Facility for Rare Isotope Beams, Michigan State University, East Lansing, Michigan 48824, USA}
\affiliation{Department of Physics and Astronomy, Michigan State University, East Lansing, Michigan 48824, USA}


\author{J. A. Clark}
\affiliation{Argonne National Laboratory, 9700 S Cass Ave, Lemont, IL 60439, USA}

\author{C. Dembski}
\affiliation{Facility for Rare Isotope Beams, Michigan State University, East Lansing, Michigan 48824, USA}
\affiliation{Department of Physics and Astronomy, Michigan State University, East Lansing, Michigan 48824, USA}
\affiliation{University of Notre Dame, Holy Cross Dr, Notre Dame, IN 46556, USA}

\author{P. DeYoung}
\affiliation{Hope College, 141 E 12th St, Holland, MI 49423, USA}

\author{P. Giuliani}
\affiliation{Facility for Rare Isotope Beams, Michigan State University, East Lansing, Michigan 48824, USA}

\author{E. C. Good}
\affiliation{Facility for Rare Isotope Beams, Michigan State University, East Lansing, Michigan 48824, USA}

\author{S. N. Liddick}
\affiliation{Facility for Rare Isotope Beams, Michigan State University, East Lansing, Michigan 48824, USA}
\affiliation{Department of Chemistry, Michigan State University, East Lansing, Michigan 48824, USA}

\author{S. Lyons}
\affiliation{ Pacific Northwest National Laboratory, 3335 Innovation Blvd, Richland, WA 99354, USA}

\author{D. Muecher}
\affiliation{Institute for Nuclear Physics, University of Cologne, 50937 Cologne, Germany}


\author{J. Owens-Fryar}
\affiliation{Facility for Rare Isotope Beams, Michigan State University, East Lansing, Michigan 48824, USA}
\affiliation{Department of Physics and Astronomy, Michigan State University, East Lansing, Michigan 48824, USA}

\author{A. L. Richard}
\affiliation{Facility for Rare Isotope Beams, Michigan State University, East Lansing, Michigan 48824, USA}
\affiliation{Lawrence Livermore National Laboratory, 7000 East Ave, Livermore, CA 94550, USA }
\affiliation{Department of Physics and Astronomy, Ohio University, Athens, OH 45701 USA }


\author{G. Savard}
\affiliation{Argonne National Laboratory, 9700 S Cass Ave, Lemont, IL 60439, USA}

\author{A. Sweet}
\affiliation{Lawrence Livermore National Laboratory, 7000 East Ave, Livermore, CA 94550, USA }

\author{A. Tsantiri}
\affiliation{Facility for Rare Isotope Beams, Michigan State University, East Lansing, Michigan 48824, USA}
\affiliation{Department of Physics and Astronomy, Michigan State University, East Lansing, Michigan 48824, USA}
\affiliation{ University of Regina, 3737 Wascana Pkwy, Regina, SK S4S 0A2, Canada}


\date{\today}

\begin{abstract}

In this work, we investigate the $\gamma$-ray strength function ($\gamma$SF) of $^{100}$Zr. The low-energy enhancement, or ``upbend,'' in the $\gamma$SF is of particular interest due to its potential impact on $(n,\gamma)$ reaction rates. Previous studies of Nd isotopes have shown that this upbend decreases with increasing ground-state deformation. Here, we investigate whether a similar behavior occurs along the neutron-rich Zr isotopic chain toward the strongly deformed $^{100}$Zr nucleus. In contrast to the trend observed in the Nd isotopes, we observe a clear upbend in the strongly deformed $^{100}$Zr nucleus. Comparisons with theoretical calculations suggest that the topology of the potential energy surface (PES), rather than ground-state deformation alone, may play an important role in determining the presence and strength of the upbend. This connection between the $\gamma$SF and PES topology may have implications for the generalized Brink-Axel hypothesis, and motivates further studies of nuclei with complex PES landscapes.

\end{abstract}

\maketitle


The average electromagnetic decay properties of excited nuclei are characterized by 
the $\gamma$-ray strength function ($\gamma$SF) \cite{Goriely2019PSF,Larsen2019BetaOslo}.  At low excitation energies, $\gamma$-decay can often be described in terms of transitions between individual discrete nuclear states. However, as the level density increases with excitation energy, individual transitions become unresolved and the $\gamma$-ray spectrum evolves into a quasi-continuum. In this regime, the $\gamma$SF provides a statistical description of the average $\gamma$-ray emission probabilities in excited nuclei.
 Since the $\gamma$SF arises from a large ensemble of electromagnetic transitions, its behavior reflects the underlying transition types that contribute to $\gamma$ decay. These transitions are classified according to their electromagnetic character and multi-polarity. In particular, electric dipole (E1) — associated with a change in parity —typically dominate the $\gamma$SF at higher $\gamma$-ray energies. Magnetic dipole (M1) transitions, which conserve parity, are generally weaker but can contribute significantly at lower $\gamma$-ray energies \cite{Firestone2012,Schwengner2017}. 
 
The $\gamma$SF has been extensively studied over several decades, primarily in stable nuclei. It exhibits multiple collective modes, the most prominent of which is the Giant Dipole Resonance (GDR), typically centered around $\gamma$-ray energies of $\approx 15$ MeV \cite{Bartholomew1973GSF}. At lower $\gamma$-ray energies, additional structures have been identified, including the commonly called scissors mode, pygmy dipole resonance, and magnetic spin-flip resonance \cite{Guttormsen1984Nonstatistical,Bohle1984Scissors,Bracco2019Dipole,Lanza2023Pygmy}. In this work, we focus on a distinct low-energy feature of the $\gamma$SF known as the low-energy enhancement (LEE), or ``upbend.'' This phenomenon was first observed in $^{56,57}$Fe \cite{Voinov2004Enhancement} and has since been reported in a wide range of nuclei in subsequent experimental studies \cite{Wiedeking2012Mo95,Midtbo2018M1, Larsen2018Ni70, Ingeberg2025Ni67, Simon2016RareEarth, Guttormsen2022Nd, Kheswa2017La}. The upbend was shown to exhibit a predominantly dipole character \cite{Larsen2013Fe56}, and was recently shown to correspond to M1 transitions \cite{Ronning2026}. Considerable theoretical effort has been devoted to understanding the origin and underlying nature of the upbend \cite{Larsen2010LowEnergy,BrownLarsen2014,Chen2025}. The existence of this upbend in very neutron-rich nuclei—such as those relevant to astrophysical nucleosynthesis processes—could enhance $(n,\gamma)$ reaction rates by up to 1--2 orders of magnitude~\cite{Larsen2010LowEnergy,Spyrou2024Fe60}. Consequently, developing predictive capability for the occurrence of the upbend is essential for reliable modeling of these astrophysical processes.

\begin{figure*}[t]
  \centering
  \begin{minipage}[b]{0.33\textwidth}
    \centering
    \includegraphics[width=0.9\textwidth, height = 5cm]{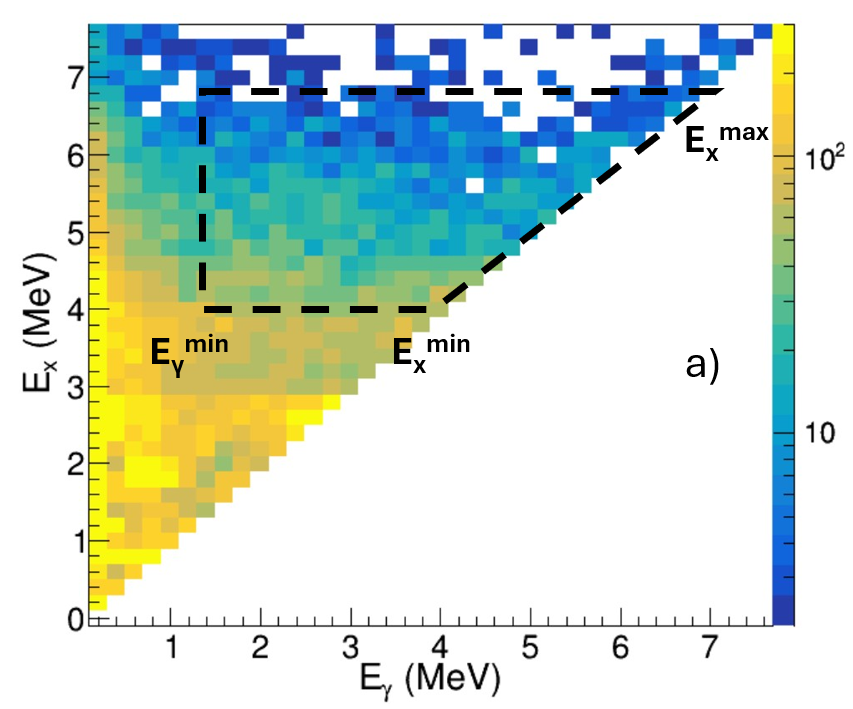}
  \end{minipage}
  \hspace{-0.75em}
  \begin{minipage}[b]{0.33\textwidth}
    \centering
    \includegraphics[width=\textwidth, height = 5cm]{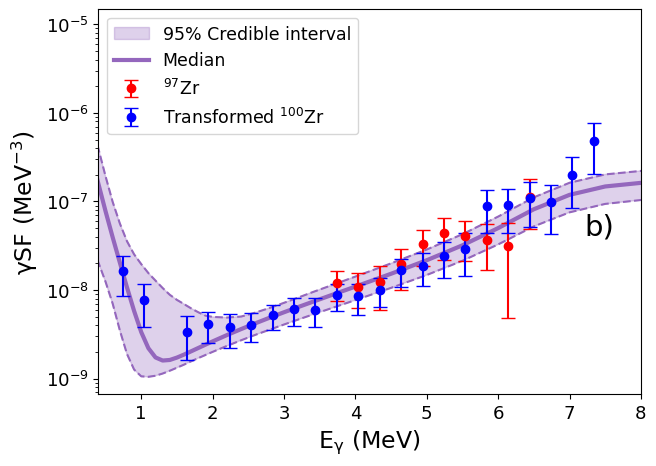}
  \end{minipage}
  \hspace{-0.75em}
  \begin{minipage}[b]{0.33\textwidth}
    \centering
    \includegraphics[width=\textwidth, height = 5cm]{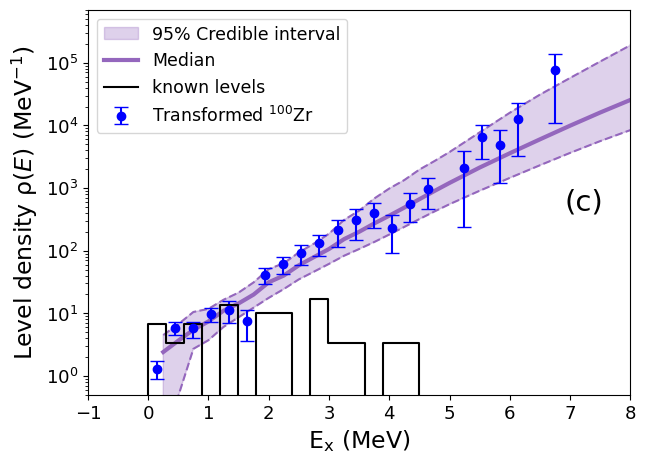}
  \end{minipage}
  \caption{a) Raw matrix populated in the $\beta$ decay of $^{100}$Y. The dashed lines correspond to the statistical region used for the extraction of $\gamma$SF and NLD. 
(b) The blue points with error bars correspond to the geometric-median-transformed $\gamma$SF of $^{100}$Zr. Also shown are the experimental $\gamma$SF data for $^{97}$Zr \cite{97ZrSebastian2026} (red points). 
(c) The blue points with error bars represent the median-transformed NLD of $^{100}$Zr. In both panels (b) and (c), the 95\% credible interval of the model predictions is shown as a purple band and the median value as the purple solid line. Further details are provided in the text.
}
  \label{fig:2dmattrix}
\end{figure*}
Despite these efforts, several fundamental questions remain regarding the electromagnetic nature of the upbend and its dependence on nuclear structure. One approach to exploring its systematics is to examine its evolution with nuclear deformation. A notable study along these lines was performed for Nd isotopes, where a clear correlation was observed \cite{Guttormsen2022Nd}. The least deformed nucleus, $^{142}$Nd ($\beta_{2} = 0.0$), exhibits a pronounced upbend, while the feature gradually weakens with increasing neutron number and deformation, ultimately vanishing in $^{151}$Nd ($\beta_{2} = 0.31$) \cite{Goriely2009}. In this Letter, we extend this investigation to Zr isotopes, focusing in particular on $^{100}$Zr. The Zr isotopic chain is predicted to exhibit an abrupt change in deformation, increasing from sphericity around $^{96}$Zr ($\beta_{2} = 0.0$) to strongly deformed around $^{100}$Zr ($\beta_{2} = 0.34$). Previous studies have established a clear upbend in the nearly spherical Zr isotopes, consistent with the behavior of the nearly spherical Nd isotopes \cite{Pathirana2026, 97ZrSebastian2026}. This motivates a study of the $\gamma$SF in $^{100}$Zr, where its significantly larger deformation would be expected to alter or suppress the upbend structure.

The experiment was carried out at Argonne National Laboratory (ANL), using the CARIBU facility \cite{Savard2011}. A $^{100}$Y beam was transported to the Summing NaI (SuN) detector \cite{simon2013} and the SuNTAN tape transport system \cite{Harris2026}.
 The SuN detector is a  total absorption spectrometer with cylindrical geometry, 16 inches in both diameter and length, with a 45 mm central axial borehole. It is segmented into eight optically isolated NaI crystals, each coupled to three photomultiplier tubes (PMTs). Individual segments measure the energy of detected $\gamma$ rays ($E_\gamma$), while the summed response over all segments provides a measure of the total excitation energy ($E_x$). At the center of the detector, a movable tape system (SuNTAN) \cite{Harris2026} was used as the implantation point for the incoming beam. The experiment was performed in a cyclic model consisting of 2 s beam-on followed by 4 s beam-off periods to allow for radioactive decay, after which the tape was advanced to remove accumulated daughter activity. One such sequence defines a single cycle. The beam consisted predominantly of $^{100}$Y ($t_{1/2} = 0.729$ s), with contaminant contributions from $^{100}$Zr ($t_{1/2} = 7.1$ s), $^{100}$Nb ($t_{1/2} = 1.4$ s), and an isomeric state of $^{100}$Nb ($t_{1/2} = 3$ s). No significant contribution from the isomeric state of $^{100}$Y ($t_{1/2}=0.949$ s) was observed in the experimental spectra. The activity of the beam components within a cycle was modeled using the Bateman equations. Time gating and subtraction techniques were then applied to remove contaminant contributions and isolate the $^{100}$Y decay following a similar  procedure described in Ref. \cite{97ZrSebastian2026}. This selection was further validated by the resulting total absorption spectrum (TAS), which showed negligible contributions from contaminant activities. Moreover, the implantation point was surrounded by the fiber-based $\beta$-detector SuNSPOT (SuN Scintillating Plastic Optical Transport)~\cite{Harris2026}, which consists of a barrel-shaped plastic scintillator for efficient particle detection. Room background was substantially suppressed by requiring coincidence with detected $\beta$ particles.

Following the $\beta$ decay of $^{100}$Y, the raw two-dimensional $(E_\gamma, E_x)$ mattrix was constructed corresponding to the population of excited states in $^{100}$Zr shown in Fig.~\ref{fig:2dmattrix}(a). For each excitation-energy bin, the $\gamma$-ray spectra were unfolded with the detector response function of SuN using the method described in Ref.~\cite{guttormsen1996}. The primary (first-generation) $\gamma$-ray distribution was then extracted through an iterative subtraction technique \cite{guttormsen1987}, yielding the primary $\gamma$-ray matrix for $^{100}$Zr. This matrix, $P(E_\gamma, E_x)$, can be factorized \cite{schiller2000} as
\begin{equation}
P(E_\gamma, E_x) \propto \rho(E_x - E_\gamma)\, \mathcal{T}(E_\gamma),
\end{equation}
where $\rho(E_x - E_\gamma)$ is the nuclear level density (NLD) at the final excitation energy and $\mathcal{T}(E_\gamma)$ is the $\gamma$-ray transmission coefficient. This factorization relies on the generalized Brink--Axel hypothesis \cite{Brink1955}. For dipole transitions, $\mathcal{T}(E_\gamma)$ is related to the $\gamma$-stregnth function $f(E_\gamma)$ through $\mathcal{T}(E_\gamma) = 2\pi f(E_\gamma) E_\gamma^3$. The functions $\rho$ and $\mathcal{T}$ were determined by a $\chi^2$ minimization within the statistical region of the  primary $\gamma$-ray matrix \cite{schiller2000}. This procedure provides the functional forms of $\rho$ and $\mathcal{T}$, but does not fix their absolute normalization or slope.  There are many functions of $\rho$ and $\mathcal{T}$ that can reproduce the experimental data and are connected through the transformations \cite{schiller2000}:
\begin{equation}
\tilde{\rho}(E_x - E_\gamma) =
A e^{\alpha (E_x - E_\gamma)}
\rho(E_x - E_\gamma),
\label{transform1}
\end{equation}

\begin{equation}
\tilde{\mathcal{T}}(E_\gamma) =
B e^{\alpha E_\gamma}
\mathcal{T}(E_\gamma),
\label{transform2}
\end{equation}
where $\alpha$ is the slope parameter, common between both the $\rho$ and $\mathcal{T}$, and $A$ and $B$ are the two additional normalization constants. 
Since the Oslo analysis only extracts the functional form of the relevant quantities, additional constraints are required to determine the three parameters $\alpha$, $A$, and $B$. Given that the $\beta$ decay of $^{100}$Y proceeds from a $1^{-}$ ground state \cite{nndc2012}, and assuming allowed $\beta$-decay transitions followed by predominantly dipole $\gamma$ emission, the populated spin range in $^{100}$Zr is restricted to $J=0–3$ of both parities. The low-lying energy level scheme of $^{100}$Zr subjected to the above mentioned restriction of spin and parity was taken from ENSDF \cite{nndc2012} to  constrain the value of the scaling parameter $A$ in NLD. The remaining two parameters are traditionally determined through external data, namely the resonance spacing parameter $D_0$ and the average radiative width $\langle \Gamma_\gamma\rangle$ at the neutron separation energy. When measuring exotic nuclei, however, these parameters are not available experimentally, and the required normalizations are taken either from systematics, or from theoretical constraints \cite{Larsen2019BetaOslo, Spyrou2014}. Another successful approach is constraining of the $\gamma$SF on neighboring nuclei, focusing on energy regions where one would expect consistent energy dependence of the $\gamma$SF \cite{Greaves2025}. The latter technique was applied here where we employed the experimentally established $\gamma$SF of $^{97}$Zr \cite{97ZrSebastian2026} 
and assumed that, in the energy region ($E_{\gamma} \gtrsim 3$ MeV ), the $\gamma$SF of $^{100}$Zr exhibits similar behavior. As shown in Ref.~\cite{97ZrSebastian2026}, the $\gamma$SF of $^{97}$Zr is in excellent agreement with that of $^{95}$Mo. While the amplitude varies, the slope of the $\gamma$SF is also in agreement with $^{91,92}$Zr isotopes \cite{Guttormsen2017}. Using the $^{97}$Zr $\gamma$SF data, the remaining two normalization parameters $\alpha$ and $B$ in Eq.~\eqref{transform2} were constrained. This was done using a Bayesian framework \cite{bayesian2,gelman2013bayesian,phillips2021get} through which the normalization processes took into account the uncertainties in both data sets, as well as the fact that the slope parameter $\alpha$ needs to be consistent between the NLD and $\gamma$SF. This method provided a statistically rigorous and consistent transformation for the $\gamma$SF and the NLD and the step-by-step procedure will be presented in a forthcoming publication \cite{Sebastian2026}. Here, we provide a concise summary. 

The starting point was the $\gamma$SF of $^{97}$Zr at $E_\gamma > 3$ MeV and the unnormalized functional form of the $^{100}$Zr $\gamma$SF and NLD. To assist with the normalization process and the uncertainty estimation in a broad energy region, we used theoretical models taken from the TALYS 2.0 reaction code \cite{talys}. The E1 $\gamma$SF was represented by the  Skyrme Hartree-Fock BCS model (strength 3 in TALYS 2.0) \cite{Goriely2002}, the M1 $\gamma$SF was described using a standard M1 Lorentzian prescription \cite{talys} (strengthM1 1 in TALYS 2.0), and for the NLD, we used the Hartree-Fock-Bogolyubov (HFB) plus combinatorial based on the BSk14 effective interaction \cite{Goriely2008} (ldmodel 5 in TALYS 2.0). 
Because these models were constrained by the experimental data, the specific model choice is not critical; other models give no significant changes to the results. The model parameters governing the $\gamma$SF were constrained to reproduce the measured $^{97}$Zr $\gamma$SF at higher $E_\gamma$ while simultaneously describing the $^{100}$Zr $\gamma$SF after applying the transformation in Eq. (3). The transformation parameter $\alpha$, determined in the preceding step, also fixes the slope of the NLD, thereby providing a consistent constraint on the NLD model parameters. We employed a Bayesian framework to jointly infer the model parameters and their uncertainties. The resulting posterior distributions are summarized in Fig.~1(b) and (c) by the median predictions (solid purple lines) and the 95\% credible intervals (purple bands). For the $\gamma$SF, the representative transformed $^{100}$Zr data (blue points) were obtained from the geometric median of the posterior samples, with statistical uncertainties shown by the error bars. For the NLD, for which $\alpha$ is the only transformation parameter, the representative transformed data were obtained using the median posterior value of $\alpha$ and are shown in Fig.~1(c) together with the known discrete levels (solid line). Details of the Bayesian implementation are given in Ref.~\cite{Sebastian2026}.

 It can be observed in Fig. \ref{fig:2dmattrix}(b) that the $\gamma$SF of $^{100}$Zr exhibits a low energy enhancement. This goes against the expectation based on the previous systematic study on Nd isotopes \cite{Guttormsen2022Nd} where the isotope $^{151}$Nd, which has roughly the same deformation parameter $\beta_2$ as $^{100}$Zr, does not show a sign of an upbend. To investigate this surprising behavior we performed theoretical calculations using the quasi-particle random phase approximation (QRPA) \cite{Goriely2025}.

\begin{figure}[htb!]
  \centering
  \includegraphics[width=0.48\textwidth]{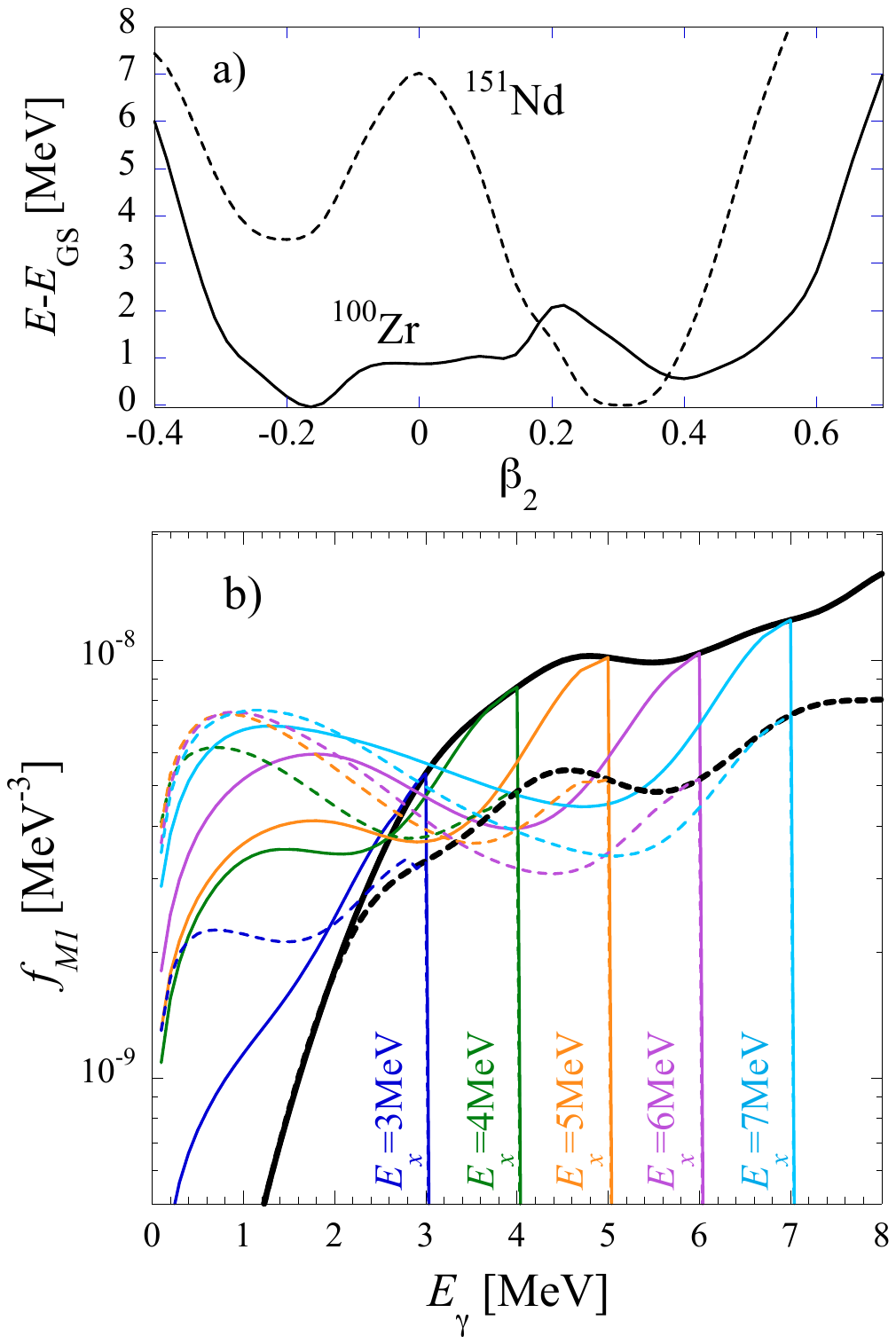}
  \caption{a) HFB potential energy surface of $^{100}$Zr and $^{151}$Nd calculated with the D1M effective interaction as a function of the quadrupole deformation $\beta_2$. 
  b) De-excitation M1 $\gamma$SF in the prolate (colour solid lines) and oblate (colour dashed lines) for $^{100}$Zr as a function of the photon energy $E_\gamma$ for various excitation energies $E_x$. The thick red lines correspond to the M1 photoabsorption $\gamma$SF in the prolate (solid line) or the oblate (dashed line) wells. 
  }
  \label{fig:qrpa}
\end{figure}

Various microscopic approaches, including the QRPA, the quasiparticle-phonon model and their improved variants, have been developed and successfully applied to describe giant multipole resonances in both non-relativistic  \cite{Colo2001,Peru2011,Frosini2024} 
and relativistic  \cite{Ring2007,Egorova2016} frameworks. The nuclear shell model has also been extensively used to describe electromagnetic excitations \cite{Karampagia2017,Sieja2017}, though essentially restricted to light nuclei. 
However, most of the above-mentioned studies are based on the photoabsorption $\gamma$SF on the ground state which does not reflect the physical phenomenon taking place in the present experiment, nor during radiative neutron captures. To do so and in particular to understand the M1 upbend, theories describing the de-excitation $\gamma$SF need to be considered. The M1 character of the de-excitation $\gamma$SF has been successfully explained by shell model calculations \cite{Schwengner2013,Sieja2017,Sieja2023} which also suggested a connection between the upbend and scissors resonance, hence also with the nuclear deformation  \cite{Schwengner2017PRL, Frauendorf2022,Chen2025}. QRPA calculations of the de-excitation $\gamma$SF  have also successfully demonstrated the systematic presence of a low-energy M1 upbend \cite{Goriely2025}. For this reason, such calculations based on the Gogny D1M interaction \cite{Goriely2009} are used here to interpret the $^{100}$Zr experimental data.


As shown in Fig.~\ref{fig:qrpa}(a), the $^{100}$Zr potential energy surface (PES), obtained within the mean-field Hartree--Fock--Bogoliubov (HFB) framework, is remarkably broad, exhibiting nearly degenerate oblate and prolate minima. Such a soft energy landscape is expected to favor shape coexistence, as also suggested by Monte Carlo shell model ~\cite{Tomoaki2016} and supported by experimental observations~\cite{Mach1989}. The resulting configuration mixing, including spherical components, may explain why $^{100}$Zr behaves as a ``spherically equivalent'' nucleus and exhibits an upbend despite its strongly deformed ground state. In contrast, although $^{151}$Nd has a comparable ground-state deformation, its PES is considerably less soft~\cite{Goriely2009}, with two localized minima, indicating weaker shape coexistence and reduced configuration mixing. This difference may account for the absence of an observed upbend in $^{151}$Nd at the experimentally observed energies. More generally, these observations suggest that the softness of the PES may play an important role in the emergence of the low-energy upbend across different isotopes. 

The apparent connection between the PES and the $\gamma$SF may also have broader implications for the generalized Brink-Axel hypothesis. Recent experimental studies have tested the hypothesis by comparing $\gamma$SF extracted from different excitation-energy regions within the same nucleus~\cite{Markova2021,Guttormsen2016}.The nuclei investigated in these studies are characterized by relatively stiff, single-well potential-energy surfaces with a well-defined equilibrium shape. The present results raise the possibility that the topology of the PES, particularly the degree of shape coexistence and configuration mixing, may influence the observed robustness of the generalized Brink-Axel hypothesis. Systematic investigations of nuclei with markedly different PES topologies would provide a stringent test of this conjecture and could offer new insight into the microscopic origin of the low-energy enhancement.

Additionally, when considering an energy of $E_\gamma \simeq 3$~MeV where the so-called scissors mode dominates for deformed nuclei, the dipole $\gamma$SF of $^{100}$Zr (Fig.~\ref{fig:qrpa}(b)) is found to be about 6 times lower than the one of $^{151}$Nd \cite{Guttormsen2022Nd} but very similar to the one observed for the spherical $^{142}$Nd or $^{92}$Zr \cite{Guttormsen2017}. This suggests again that $^{100}$Zr behaves as a spherically equivalent nucleus with a negligible scissors component. 
It should also be noted that the dipole $\gamma$SF of $^{100}$Zr remains relatively similar to that of $^{151}$Nd around $E_\gamma \simeq 1$ MeV. A direct comparison at lower $\gamma$-ray energies is limited by the experimentally accessible energy range in $^{151}$Nd. Reaching such low $\gamma$-ray energies remains, however, extremely challenging experimentally.

Since it still remains too complex to exploit such an expected configuration mixing at the QRPA level, QRPA calculations of the de-excitation $\gamma$SF have been performed for both the oblate and prolate deformations, separately, within the framework described in Ref.~\cite{Goriely2025}.
Fig.~\ref{fig:qrpa}(b) shows that, and in contrast to the photoabsorption case, QRPA predicts a significant M1 upbend of $\gamma$SF in both the prolate and oblate wells for excitation energies $\mathrm{E_x}\ga 4$~MeV. The upbend in the HFB oblate ground state is seen to be even more prominent than in the prolate minimum. For both deformations and in both the absorption and de-excitation conditions, a scissors component around 3-5~MeV is also predicted and not seen to negatively interfere with the presence of the upbend. Note that the upbend for excitation energies below the neutron separation energies are found to be lower than those found in Fig. ~\ref{fig:2dmattrix}(b) which represents the full dipole strength, including the E1 component. 
Clearly, the present calculations show that the M1 $\gamma$SF is deformation-dependent, in particular at low $\gamma$-ray energies, but they do not question the presence of an upbend. Furthermore, the QRPA results indicate that the M1 component depends on the excitation energies as shown in Fig.~\ref{fig:qrpa}(b) . This observation is directly linked to the previous discussion on generalized Brink–Axel hypothesis. Although previous experimental campaigns have generally shown that the $\gamma$SF is independent of excitation energy ~\cite{Markova2021,Guttormsen2016}, the present calculations suggest that nuclei with complex non-trivial PES may provide important systems for further testing its validity. Additional experimental studies are therefore needed to investigate the $\gamma$SF in such nuclei.

In summary, we performed an experimental investigation of statistical properties in $^{100}$Zr populated through the $\beta$ decay of $^{100}$Y. The extracted $^{100}$Zr $\gamma$SF exhibits a low energy enhancement, despite the expectation from previous measurements that the upbend should weaken or disappear in strongly deformed nuclei. We explain the observed behavior using theoretical QRPA calculations, which show a soft potential energy surface in $^{100}$Zr, indicating strong configuration mixing and shape coexistence. We encourage additional investigations to confirm this interpretation in other nuclei so that we can improve the understanding of the upbend and its presence (or not) in nuclei not accessible by experiment.

\section{\label{sec:level1}Acknowledgement}

We thank the staff at ANL for their support during the preparation and execution of the experiment. This material is based upon work supported by the U.S. Department of Energy (DOE), Office of Science, Office of Nuclear Physics, under Contract No. DE-AC02-06CH11357 and DE-SC0023633. This research made use of resources at ANL’s ATLAS facility, a DOE Office of Science User Facility. We further acknowledge work performed under the auspices of the U.S. Department of Energy by Lawrence Livermore National Laboratory under Contract No. DE-AC52-07NA27344. Additional support was provided by the Laboratory Directed Research and Development Program at Pacific Northwest National Laboratory, operated by Battelle for the DOE. We also acknowledge support from the U.S. National Science Foundation under Grant Nos. PHY-1848177 (CAREER), PHY-2209429, PHY-2514797, PHY-2209138, PHY-2310059 and DGE-2236418. Support from the National Nuclear Security Administration is gratefully acknowledged under Award No. DE-NA0003996 and through the Stewardship Science Academic Alliances program under DOE Award No. DE-NA0003906.

\bibliography{apssamp}

\end{document}